\documentclass[aps,pra,twocolumn,superscriptaddress,amsmath,amssymb,floatfix]{revtex4-2}
\usepackage{graphicx,booktabs,xcolor,braket,tikz,amsthm}
\usepackage[colorlinks=true,linkcolor=blue!50!black,citecolor=blue!50!black,urlcolor=blue!50!black]{hyperref}
\usetikzlibrary{arrows.meta,positioning,fit,calc}

\newtheorem{theorem}{Theorem}

\newtheorem{proposition}{Proposition}
\theoremstyle{definition}

\newcommand{\tr}{\mathrm{Tr}}

\begin{document}

\title{Where does the charge go? Encrypted quantum cloning under a conservation law}
\author{Nalan Kandirmaz}
\affiliation{Department of Physics, Mersin University, 33343 Mersin, T\"urkiye}
\date{\today}

\begin{abstract}
Encrypted quantum cloning distributes an unknown qubit among several encrypted signals, each recoverable
with a shared key. We ask what quantum confidentiality costs when the encoder must respect a conservation
law and so be covariant under a $U(1)$ symmetry with a transversal charge, and answer it by following where
the logical charge goes. A charge budget set by the access structure shows that perfect recovery confines the
input-dependent charge to the intersection of the authorized sets, which in encrypted cloning is the key;
covariance, perfect recovery and a secret key are therefore incompatible, and the key's charge spread bounds
its unavoidable leakage from below. Perfect secrecy of every individual share instead forces the whole logical charge into
a discarded reservoir, rules out isometric encoders, and limits the recovery fidelity to
$F_e\le\tfrac12[1+\sqrt{1-(\Delta T_L/\Delta T_R)^2}]$. For two clones and a two-qubit key we construct
explicit covariant encoders and decoders from the Higuchi--Sudbery state and give their fidelities in closed
form: one keeps every output qubit secret, the other keeps the whole key and every signal secret, by pairing
that state with its complex conjugate so that the key's coherences cancel, and pays for it in fidelity. A concave relaxation bounds every
scheme from above; evaluated numerically, it gives evidence that enlarging the key improves the attainable
fidelity for three clones under qubit secrecy. Dropping covariance, secrecy still leaves an exact imprint on any charge-conserving
implementation driven by a control field: the discarded degrees of freedom hold on average one quantum more for input $\ket1$
than for $\ket0$, and their energy fluctuations limit recovery. For a coherent field of $\bar N$ photons this
gives $1-F_e\gtrsim1/(16\bar N)$, whose leading coefficient an explicit scheme attains asymptotically.
Encoding the qubit within a single charge
sector, as in dual-rail qubits, removes the obstruction.
\end{abstract}

\maketitle

\section{Introduction}

The no-cloning theorem \cite{WoottersZurek} forbids copying an unknown quantum state. Yamaguchi and Kempf
showed that the prohibition can be sidestepped in a precise sense: any number of \emph{encrypted} clones of a
qubit can be produced, each of which can be decrypted with a shared key, but only once
\cite{YamaguchiKempf}. Encrypted cloning has since been implemented on superconducting hardware
\cite{YamaguchiExp}, generalized to qudits \cite{Ceara,LimLo}, related to absolutely maximally entangled
states and quantum secret sharing \cite{LimLo,GianiniAccess}, its leakage structure has been classified
\cite{GianiniLeak,GianiniFull,BaiQudit,RoyGupta} and its noise channels characterized
\cite{LiNoise}, and it has been used as a metrological
primitive \cite{KandirmazPRA} and for secret-shared gate teleportation \cite{RoyTeleport};
approximate implementations have been formulated as channels, with the concealment of each signal
bounded by the square root of the recovery infidelity at any other authorized location \cite{BagBosonic}.

All of these works assume that any unitary can be applied. Physical encoders, however, are constrained by
conservation laws---of energy, angular momentum or particle number. Without symmetry-breaking resources such as
a control field, the encoding channel is then \emph{covariant} under the corresponding symmetry.
Conservation laws were used early on to constrain cloning itself \cite{vanEnk}, where ancillas carry the
compensating angular momentum; that argument uses occupation numbers alone, holds classically, and relates
the cloning and universal-NOT fidelities, whereas here the same bookkeeping constrains confidentiality and
the resulting loss is one of coherence.
For quantum error correction the consequences are well known: by the
Eastin--Knill theorem \cite{EastinKnill} and its approximate versions
\cite{Hayden2021,Faist2020,ZhouLiuJiang,KongLiu,LiuZhou,TajimaSaito,Alexander}, a code covariant under a continuous
symmetry cannot correct erasures perfectly, and its error is set by how well the erased subsystems or the
environment act as a reference frame \cite{BRS2007,WoodsAlhambra,Yang2022}.

Encrypted cloning asks for more than error correction. Besides recoverability from every key--signal pair,
it demands \emph{confidentiality}: the key and each signal must reveal nothing on their own. We therefore ask
whether quantum confidentiality has an unavoidable physical cost under a conservation law, and answer it for
encrypted cloning by following one quantity: \emph{where does the logical charge go?}

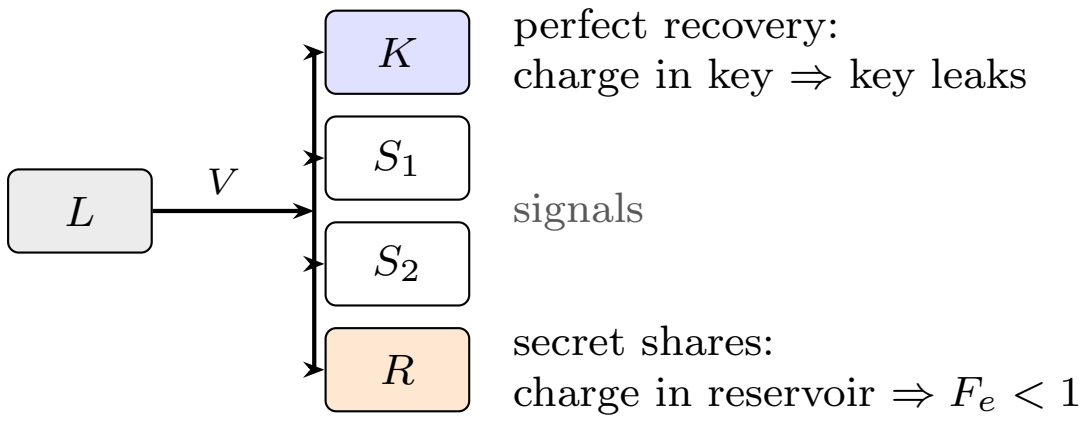
\begin{figure}[t]
\centering
\begin{tikzpicture}[font=\footnotesize,
  box/.style={draw,rounded corners=2pt,minimum width=0.95cm,minimum height=0.55cm,inner sep=1pt},
  arr/.style={-{Stealth[length=4pt]},thick}]
\node[box,fill=gray!15] (L) at (0,0) {$L$};
\node[box,fill=blue!12] (K) at (2.1,1.05) {$K$};
\node[box] (S1) at (2.1,0.35) {$S_1$};
\node[box] (S2) at (2.1,-0.35) {$S_2$};
\node[box,fill=orange!18] (R) at (2.1,-1.05) {$R$};
\draw[arr] (L) -- (1.55,0); \node[above] at (0.95,0) {\scriptsize $V$};
\draw[thick] (1.55,1.05) -- (1.55,-1.05);
\foreach \n in {K,S1,S2,R} \draw[arr] (1.55,0 |- \n) -- (\n.west);
\node[align=left,anchor=west] at (2.75,1.05) {perfect recovery:\\charge in key $\Rightarrow$ key leaks};
\node[align=left,anchor=west] at (2.75,-1.05) {secret shares:\\charge in reservoir $\Rightarrow F_e<1$};
\node[anchor=west,gray!70!black] at (2.75,0) {signals};
\end{tikzpicture}
\caption{Encrypted cloning under a conservation law. A covariant isometry $V$ maps the logical qubit $L$ to
a key $K$, signals $S_i$ and a discarded reservoir $R$. In the two limits of Theorem~\ref{thm:budget} the
input-dependent charge resides in the key (perfect recovery) or in the reservoir (secret shares); in
between, part of it may reside in the signals.}
\label{fig:scheme}
\end{figure}

Our answer has four parts (Fig.~\ref{fig:scheme}). First, a charge budget (Theorem~\ref{thm:budget})
shows that perfect recovery confines the charge to the core of the access structure---the key---so that a
covariant scheme cannot be perfectly recoverable and have a secret key; the canonical erasure-code no-go
theorem \cite{Hayden2021} is the special case of an empty core. Second, if all shares are secret, the charge
must be exported to a discarded reservoir and the fidelity obeys a closed-form bound
(Theorem~\ref{thm:fid}) which, inverted, is a resource requirement on the reservoir. Third, for two
clones we give explicit covariant encoders and decoders in closed form: one that attains the leakage threshold
exactly, and two with secret shares built on the Higuchi--Sudbery state \cite{HiguchiSudbery}---for full share
secrecy together with its complex conjugate (Propositions~\ref{prop:flag}--\ref{prop:share}). A concave
relaxation then bounds every scheme from above (Proposition~\ref{prop:ub}). Fourth, we drop covariance and allow
any charge-conserving implementation driven by a control field (Theorem~\ref{thm:var}). Secrecy then leaves an
exact energy imprint, a one-quantum difference in the mean energy of the discarded degrees of freedom, and their
energy fluctuations limit recovery; for a coherent control field this gives an inverse-photon-number bound on
the infidelity, whose leading coefficient an explicit dual-rail scheme attains asymptotically
(Proposition~\ref{prop:attain}). The obstruction disappears when the qubit is encoded within a single charge sector.

The general bounds use the complementary-channel technique of covariant error correction
\cite{Faist2020,LiuZhou,TajimaSaito}. For a pure-state secret-sharing scheme these bounds are
already complete: secrecy of a set is equivalent to recoverability from its complement \cite{Gottesman2000}, so a
covariant scheme is a covariant erasure code, and its limits are those of
Refs.~\cite{Faist2020,ZhouLiuJiang}. Encrypted cloning is different. Its authorized sets overlap in the key
and part of the system is discarded, so secrecy is a separate requirement, and it carries its own cost.
What is new is the role of the access structure and of secrecy: under a
conservation law, confidentiality and recoverability cease to be independent design goals, the access
structure decides where the input-dependent charge must reside, and the secrecy requirement decides whether
it must leave the shares altogether. The fidelity bound turns this obstruction into a quantitative resource
requirement, giving a protocol-independent limitation and the resource it implies.

\section{Setting}\label{sec:setting}

A logical system $L$ is encoded by a channel $\mathcal{E}:L\to P_1\cdots P_m$ into $m$ shares. For a set of
shares $A$ we take the worst-case recovery error
\begin{equation}
\delta_A=\min_{\mathcal{D}_A}\max_{\rho_{LL'}}P\big[(\mathcal{D}_A\circ\tr_{\bar A}\circ\mathcal{E}\otimes\mathrm{id}_{L'})(\rho_{LL'}),\rho_{LL'}\big],
\end{equation}
with $P$ the purified distance and $L'$ a reference system. $A$ is \emph{authorized} if $\delta_A$ is
small (zero for perfect recovery); $\mathcal{A}$ is the family of authorized sets and
$\delta=\max_{A\in\mathcal{A}}\delta_A$. The \emph{core} is $C=\bigcap_{A\in\mathcal{A}}A$. For encrypted
cloning with signals $S_1,\dots,S_n$ and key $K$ the minimal authorized sets are $\{K,S_i\}$ and $C=K$,
the key being defined as the common intersection of the redemption sets as in Ref.~\cite{GianiniAccess}; for
a $((k,m))$ threshold scheme \cite{CGL1999,Gottesman2000} with $k<m$ the core is empty. We report the
entanglement fidelity $F_e^{(i)}=\bra\Phi(\mathcal{D}_i\circ\tr_{\overline{KS_i}}\circ\mathcal{E}\otimes\mathrm{id})(\Phi)\ket\Phi$
with $\ket\Phi$ maximally entangled, and $F_e=\min_iF_e^{(i)}$.

$\rho^\psi_X$ is the reduced output on a subsystem $X$ for input $\psi$; a share is \emph{secret} if its
reduced output does not depend on the input. \emph{Share secrecy} requires this of the key as a whole and of
each signal, as in encrypted cloning; the weaker \emph{qubit secrecy} requires it of every output qubit.
Throughout, secrecy is the input independence of each individual share, the key counting as one share; it
does not imply secrecy against coalitions of unauthorized shares, which we do not analyse.

$L$ carries a charge $T_L$, the shares local charges $T_j$ with transversal total $T_P=\sum_jT_j$, and the
encoder is covariant if
$\mathcal{E}(e^{-i\theta T_L}\rho\,e^{i\theta T_L})=e^{-i\theta T_P}\mathcal{E}(\rho)e^{i\theta T_P}$. The same
transversal $U(1)$-covariance condition was imposed on cloning maps in Ref.~\cite{DArianoLoPresti}, there as a
design restriction for optimizing the fidelity on a restricted family of inputs, with no reservoir and no
secrecy requirement. By the
covariant Stinespring theorem \cite[Appendix~B, Theorem~8]{KeylWerner}, every covariant channel has a
Stinespring isometry $V:L\to P\otimes R$ and a charge $T_R$ on the discarded reservoir $R$ that intertwine
the charges,
\begin{equation}
(T_P\otimes\mathbb{1}+\mathbb{1}\otimes T_R)\,V=V\,(T_L-c\,\mathbb{1})
\label{eq:charge}
\end{equation}
for a constant $c$; $R$ is trivial for isometric encoders. In particular $V$ maps each eigenvector of $T_L$
into an eigenspace of the total charge. $\Delta X=\lambda_{\max}(X)-\lambda_{\min}(X)$ is a spectral width,
$\Delta t_j=\Delta T_j$, and
$D_X=\tfrac12\|\rho^{\psi}_X-\rho^{\phi}_X\|_1$ for extremal eigenvectors $\psi,\phi$ of $T_L$. A secret
share has $D_X=0$; the converse does not hold, since $D_X$ compares only the two extremal eigenvectors, and
the hypotheses below use $D_X=0$ alone. Spectral widths are assumed finite wherever they appear in
Theorems~\ref{thm:budget} and~\ref{thm:fid}. Theorem~\ref{thm:var} constrains charge fluctuations
instead, and its control charge may be unbounded, as a photon number is.

\section{Where the charge goes}\label{sec:general}

\begin{theorem}[Charge budget]\label{thm:budget}
For a covariant encoder with transversal charge,
\begin{equation}
\Delta T_L\ \le\ \sum_{j=1}^m\Delta t_j\,D_j+\Delta T_R\,D_R ,
\label{eq:budget}
\end{equation}
where $D_j\le2\delta$ for every share outside the core and $D_R\le2\delta$. Consequently, for a nontrivial
logical charge ($\Delta T_L>0$):
\begin{itemize}\setlength\itemsep{0pt}
\item[(a)] \emph{Perfect recovery} ($\delta=0$): $\sum_{j\in C}\Delta t_j D_j\ge\Delta T_L$. If $C=\emptyset$,
no covariant scheme exists; otherwise the core cannot be secret.
\item[(b)] \emph{Secret shares} ($D_j=0$ for all $j$): $\Delta T_L\le\Delta T_RD_R\le2\delta\,\Delta T_R$, so the
reservoir carries the whole charge and no isometric scheme exists.
\item[(c)] \emph{In general}:
$\sum_{j\in C}\Delta t_jD_j\ge\Delta T_L-2\delta\big(\sum_{j\notin C}\Delta t_j+\Delta T_R\big)$.
\end{itemize}
\end{theorem}
\begin{proof}
Taking expectation values of Eq.~\eqref{eq:charge} in $\psi$ and $\phi$ and subtracting,
$\Delta T_L=\sum_j\tr[T_j(\rho^\psi_j-\rho^\phi_j)]+\tr[T_R(\rho^\psi_R-\rho^\phi_R)]$. For traceless
Hermitian $X$, $|\tr[TX]|=|\tr[(T-m\mathbb{1})X]|\le\tfrac{\Delta T}{2}\|X\|_1$ with $m$ the spectral
midpoint, which gives Eq.~\eqref{eq:budget}. If $j\notin C$, some authorized $A$ has $j\in\bar A$; by the
complementarity theorem \cite{KSW2008,BenyOreshkov} the state of $\bar AR$ is within purified distance
$\delta_A$ of an input-independent state, so $D_j,D_R\le2\delta$. Items (a)--(c) follow.
\end{proof}

Item (a) with $C=\emptyset$ is the no-go theorem of Ref.~\cite{Hayden2021}, whose proof uses the same
single-share argument; item (c) specializes the charge-absorption mechanism of
Refs.~\cite{Faist2020,TajimaSaito,LiuZhou} to an access structure. What the core adds is the \emph{location}
of the charge. For encrypted cloning, (a) states that covariance, perfect recovery and a secret key are
mutually incompatible, whatever the reservoir: some key share has $D_j\ge\Delta T_L/(|K|\Delta t)$. Since
$(\Delta t_j)^2$ is the largest quantum Fisher information any state of share $j$ can have for the phase
generated by $T_j$ \cite{BraunsteinCaves,GLM2006}, item (a) can also be written
$\sum_{j\in C}\sqrt{F_Q^{\max}(T_j)}\,D_j\ge\Delta T_L$: the
spectral width of the key's charge, equivalently the largest Fisher information its generator permits,
controls how distinguishable the key must be. The same spectral widths appear in the metrological analysis of
encrypted cloning \cite{KandirmazPRA}. Away from the two limits, (c) allows part of the charge to sit
in the signals.

If all shares are to be secret, item (b) moves the charge out of them altogether, and the cost is fidelity:

\begin{theorem}[Fidelity bound]\label{thm:fid}
For a covariant encoder with $\Delta T_L>0$, let the mean total share charge $\langle T_P\rangle$ be the
same for both extremal eigenvectors of $T_L$, as it is whenever every share is secret. Then the reservoir's charge spread
necessarily obeys $\Delta T_R\ge\Delta T_L$, and the entanglement fidelity of recovering a qubit from any authorized set obeys
\begin{equation}
F_e\ \le\ \frac12\left[1+\sqrt{1-\big(\Delta T_L/\Delta T_R\big)^2}\,\right].
\label{eq:fid}
\end{equation}
Equivalently, a fidelity $F_e\ge\tfrac12$ requires $\Delta T_R\ge\Delta T_L/[2\sqrt{F_e(1-F_e)}]$.
\end{theorem}
\begin{proof}
Let $W:L\to L'\otimes E$ be a Stinespring isometry of the composed encoding--decoding channel, $E\supseteq R$,
and $\ket{e_{ii}}=(\bra i\otimes\mathbb{1})W\ket i$. Then
$F_e=\tfrac14\|\ket{e_{00}}+\ket{e_{11}}\|^2\le\tfrac12(1+|\braket{e_{00}|e_{11}}|)$. Since
$\braket{e_{00}|e_{11}}=\bra0W^\dagger(\ket0\!\bra1\otimes\mathbb{1})W\ket1$ involves a contraction on $L'$,
Uhlmann's theorem and monotonicity give $|\braket{e_{00}|e_{11}}|\le F(\rho^0_R,\rho^1_R)\le B(p,q)$, where
$p,q$ are the distributions of $T_R$ and $B=\sum_r\sqrt{p_rq_r}$. Taking expectations of Eq.~\eqref{eq:charge} in $\psi$ and $\phi$
and subtracting, the input-independence of $\langle T_P\rangle$ makes their means differ by $\Delta T_L$. With $s=\sqrt p$, $t=\sqrt q$ and $c$ the spectral midpoint of $T_R$,
$\Delta T_L=\sum_r(r-c)(s_r-t_r)(s_r+t_r)\le\tfrac{\Delta T_R}2\|s-t\|\|s+t\|=\Delta T_R\sqrt{1-B^2}$. Since
$0\le B\le1$, this already forces $\Delta T_R\ge\Delta T_L$, so the square root in Eq.~\eqref{eq:fid} is
real; rearranging for $B$ and inserting it in $F_e\le\tfrac12(1+B)$ gives Eq.~\eqref{eq:fid}.
Solving the bound for $\Delta T_R$ gives the second form.
\end{proof}

Qubit secrecy already meets the hypothesis, since $T_P$ is a sum of single-qubit charges, so Eq.~\eqref{eq:fid} covers the qubit-secret schemes of
Sec.~\ref{sec:ec} as well as the share-secret ones.

The overlap inequality $B\le\sqrt{1-(\Delta T_L/\Delta T_R)^2}$ is sharp: equality holds for $p$
supported on the two extreme charges with weights $\tfrac12\mp\Delta T_L/(2\Delta T_R)$ and $q$ its
reflection. Whether a secret encrypted-cloning scheme saturates Eq.~\eqref{eq:fid} itself is a separate
question; for the two-clone schemes below it does not. With $x=\Delta T_L/\Delta T_R$, the bound reads
$1-F_e\ge\tfrac14x^2+\tfrac1{16}x^4+O(x^6)$, the inverse-square behaviour known from bounded reference frames
\cite{Yang2022} and covariant codes \cite{Faist2020}; here it is the price of secrecy. For
$\Delta T_L=1$, fidelities of $0.9$, $0.99$ and $0.999$ require $\Delta T_R\ge1.67$, $5.03$ and $15.8$.

A square-root relation of a different kind holds with no symmetry constraint: accurate recovery at one
authorized location forces every individual signal to be nearly input independent \cite{BagBosonic}. That
argument applies to a signal because it lies outside some authorized set, and so does not reach the key,
which lies in every one; Theorem~\ref{thm:budget}(a) concerns precisely the key.

\section{Encrypted cloning}\label{sec:ec}

From now on $T_L=Z/2$ and every physical qubit carries $Z_j/2$. The canonical protocol \cite{YamaguchiKempf}
is not covariant: for $n=2,3,4$ every one- and two-qubit marginal of its output is input-independent (the
smallest informative subsets have three qubits, consistent with Refs.~\cite{GianiniLeak,GianiniFull}), so by
the argument of Theorem~\ref{thm:budget}(b) it conserves no charge built from one- and two-body terms. We
therefore construct covariant schemes directly. All results in this section are analytic; a numerical
optimization over all covariant encoders and decoders, used only as a check, is described in
Appendix~\ref{app:num}.

\subsection{The leakage threshold is exact}\label{sec:leak}

Let each output qubit leak at most
$\varepsilon_j=\max_\rho\tfrac12\|\mathcal{E}_j(\rho)-\mathcal{E}_j(\mathbb{1}/2)\|_1\le\varepsilon$. For covariant encoders
the maximum over the Bloch sphere is attained at Pauli eigenstates: each single-qubit marginal channel
$\mathcal{E}_j$ is phase-covariant, so $\mathcal{E}_j(\rho)-\mathcal{E}_j(\mathbb{1}/2)$ has Bloch vector
$(\lambda_\perp R_\varphi(x,y),\lambda_zz)$ with $R_\varphi$ a rotation, whose length is largest on the
equator or at the poles. For $n$ clones and a key of $|K|$ qubits, Theorem~\ref{thm:budget}(a) implies that
perfect recovery requires $\varepsilon\ge1/(2|K|)$, since some key qubit must have $D_j\ge1/|K|$ and
$D_j\le2\varepsilon_j$. For a two-qubit key the bound $\varepsilon=1/4$ is attained by the following construction:

\begin{proposition}\label{prop:flag}
With $\tau=\mathbb{1}/2$, the covariant channel
$\mathcal{E}(\rho)=\tfrac12\rho_{K_1}\otimes\tau_{K_2}\otimes\ket{00}\!\bra{00}_{S_1S_2}+\tfrac12\tau_{K_1}\otimes\rho_{K_2}\otimes\ket{11}\!\bra{11}_{S_1S_2}$
has secret signals, single-qubit key leakage $\varepsilon=1/4$, and $F_e=1$ from $(K,S_i)$ for each $i$.
\end{proposition}
\begin{proof}
The input is placed in one key qubit chosen by a classical flag, repeated in each signal; the flags and
$\tau$ are charge-invariant, so the channel is covariant. Each signal is $\ket0$ or $\ket1$ with probability
$\tfrac12$ whatever the input. Each key qubit holds $\tfrac12\rho+\tfrac14\mathbb{1}$, at trace distance
$\tfrac14\|\rho-\mathbb{1}/2\|_1\le\tfrac14$ from $\mathbb{1}/2$, with equality for pure $\rho$. A signal tells
which key qubit to read.
\end{proof}

The scheme puts the whole charge in the key, as Theorem~\ref{thm:budget}(a) demands; the key pair is not
secret.

\subsection{Explicit schemes with secret shares}

We now turn to $\varepsilon=0$, where by Theorem~\ref{thm:budget}(b) the charge must go to a reservoir. Order the
output as $K_1K_2S_1S_2$, let $\omega=e^{2\pi i/3}$, and define
\begin{align}
\ket{M_4}&=\tfrac1{\sqrt6}\big[(\ket{0011}+\ket{1100})+\omega(\ket{0101}+\ket{1010})\nonumber\\
&\qquad+\omega^2(\ket{0110}+\ket{1001})\big],\label{eq:hs}\\
\ket{W}&=\tfrac12\big(\ket{0001}+\ket{0010}+\ket{0100}+\ket{1000}\big),
\end{align}
with $\ket{\bar W}=X^{\otimes4}\ket W$ and $\ket{M_4^\ast}$ the complex conjugate of $\ket{M_4}$. The state
\eqref{eq:hs} is the four-qubit Higuchi--Sudbery state \cite{HiguchiSudbery}. Its phases form a proper
3-edge-colouring of the complete graph $K_4$ on the four qubits, one colour per perfect matching; at every
vertex the incident edges carry $1,\omega,\omega^2$, which is what makes the coherences below cancel. Both
schemes are decoded by a unitary on $K_1K_2S_1$ that we give explicitly. Splitting by the value of $S_2$,
\begin{align*}
\ket{M_4}&=\tfrac1{\sqrt2}\big(\ket{x_0}\ket0+\ket{x_1}\ket1\big),\\
\ket{M_4^\ast}&=\tfrac1{\sqrt2}\big(\ket{x_0^\ast}\ket0+\ket{x_1^\ast}\ket1\big),\\
\ket{W}&=\tfrac{\sqrt3}2\ket{w_0}\ket0+\tfrac12\ket{000}\ket1,\\
\ket{\bar W}&=\tfrac12\ket{111}\ket0+\tfrac{\sqrt3}2\ket{w_1}\ket1,
\end{align*}
with $\ket{x_0}=(\ket{110}+\omega\ket{101}+\omega^2\ket{011})/\sqrt3$,
$\ket{x_1}=(\ket{001}+\omega\ket{010}+\omega^2\ket{100})/\sqrt3$,
$\ket{w_0}=(\ket{001}+\ket{010}+\ket{100})/\sqrt3$ and $\ket{w_1}=(\ket{011}+\ket{101}+\ket{110})/\sqrt3$. The
eight states $\ket{x_0},\ket{x_0^\ast},\ket{w_1},\ket{111}$ and $\ket{x_1},\ket{x_1^\ast},\ket{w_0},\ket{000}$ form an
orthonormal basis of $K_1K_2S_1$, because $1+\omega+\omega^2=0$.

\emph{Qubit secrecy.} With a two-level reservoir of charge $T_R=r_0\ket0\!\bra0+(r_0-3)\ket1\!\bra1$, take
\begin{align}
V\ket0&=\ket{M_4}\ket0_R,\nonumber\\
V\ket1&=\sqrt{\tfrac23}\ket{\bar W}\ket0_R+\sqrt{\tfrac13}\ket{0000}\ket1_R.
\label{eq:explicit}
\end{align}

\begin{proposition}\label{prop:k4}
The encoder \eqref{eq:explicit} is covariant and qubit-secret, and decryption from $(K,S_i)$ achieves
\begin{equation}
F_e=\frac{3+1/\sqrt3}{4}=0.894338 .
\end{equation}
\end{proposition}
\begin{proof}
\emph{Covariance}: the branches $\ket{M_4}$, $\ket{\bar W}$, $\ket{0000}$ have output charges $0,-1,+2$; with
$r_0=\tfrac12-c$ the reservoir's charge gap of $3$ makes the total charge $t_i-c$ on every branch.
\emph{Secrecy}: every qubit has $P(1)=\tfrac12$ for both inputs ($\tfrac23\cdot\tfrac34=\tfrac12$ for
$\ket1$); a single-qubit cross term $\tr_{\neg j}\ket{M_4}\!\bra{\bar W}$ collects one term per edge at vertex
$j$, weighted by $1,\omega,\omega^2$, and vanishes.
\emph{Decoding}: the unitary $\ket{x_0}\mapsto\ket0\ket{g_0}$, $\ket{111}\mapsto\ket1\ket{g_0}$,
$\ket{x_1}\mapsto\ket0\ket{g_1}$, $\ket{w_1}\mapsto\ket1\ket{g_1}$, $\ket{000}\mapsto\ket1\ket{g_2}$ (completed
arbitrarily) preserves the populations and aligns the $S_2$-labelled branches, so
$c=\sqrt{\tfrac23}\big(\sqrt{\tfrac12\cdot\tfrac14}+\sqrt{\tfrac12\cdot\tfrac34}\big)=\tfrac{1+1/\sqrt3}2$
and $F_e=(1+c)/2$. Exchanging $S_1$ and $S_2$ conjugates $\ket{M_4}$ and leaves $\ket W$, $\ket{\bar W}$ invariant, so
the decoder for $(K,S_2)$ is the complex conjugate of the one above, applied to $K_1K_2S_2$.
\end{proof}

\emph{Share secrecy.} The scheme \eqref{eq:explicit} is not share-secret: the key pair depends on the input.
Secrecy of the whole key is restored by letting both inputs transfer charge to the reservoir symmetrically and pairing the
Higuchi--Sudbery state with its conjugate. With a four-level reservoir $\ket a,\ket b,\ket d,\ket{d'}$ of charges
$\tfrac12,-\tfrac12,\tfrac52,-\tfrac52$ (shifted by $-c$) and $0<p<\tfrac13$, take
\begin{align}
V\ket0&=\sqrt{1-3p}\,\ket{M_4^\ast}\ket a+\sqrt{2p}\,\ket W\ket b\nonumber\\&\quad+\sqrt p\,\ket{1111}\ket d,\nonumber\\
V\ket1&=\sqrt{1-3p}\,\ket{M_4}\ket b+\sqrt{2p}\,\ket{\bar W}\ket a\nonumber\\&\quad+\sqrt p\,\ket{0000}\ket{d'}.
\label{eq:share}
\end{align}

\begin{proposition}\label{prop:share}
The encoder \eqref{eq:share} is covariant and share-secret, and decryption from $(K,S_i)$ achieves
\begin{equation}
F_e(p)=\tfrac12\Big[1-p+(1+\sqrt3)\sqrt{p(1-3p)}\,\Big].
\end{equation}
Its maximum, at $p^\ast=\big[1-(13+6\sqrt3)^{-1/2}\big]/6\simeq0.1322$, is
\begin{equation}
F_e^\ast=\frac{5+\sqrt{13+6\sqrt3}}{12}=0.819713 .
\end{equation}
\end{proposition}
\begin{proof}
Write $q=1-3p$, $r=2p$.
\emph{Covariance}: the output charges are $0,+1,-2$ for input $\ket0$ and $0,-1,+2$ for input $\ket1$; with the
stated reservoir charges the total is $t_i-c$ on every branch (branches sharing a reservoir state differ in
output charge by exactly $t_0-t_1=1$).
\emph{Signal secrecy}: $P(S_i=1)=\tfrac q2+\tfrac r4+p=\tfrac12$ for $\ket0$ and $\tfrac q2+\tfrac{3r}4=\tfrac12$
for $\ket1$; the single-signal cross terms vanish by the edge-colouring argument of Proposition~\ref{prop:k4}.
\emph{Key secrecy}: the key-pair marginals of $\ket{M_4}$ and $\ket{M_4^\ast}$ coincide,
$\mathrm{diag}(\tfrac16,\tfrac13,\tfrac13,\tfrac16)$ in the basis $00,01,10,11$ with coherence $-\tfrac16$ between $01$
and $10$; those of $\ket W$ and $\ket{\bar W}$ have populations $(\tfrac12,\tfrac14,\tfrac14,0)$ and
$(0,\tfrac14,\tfrac14,\tfrac12)$ with coherence $\tfrac14$. The populations of $00$ and $11$ for the two inputs
therefore differ by $\pm(\tfrac r2-p)=0$. The cross term $\tr_{SR}V\ket0\!\bra1V^\dagger$ collects
$\sqrt{qr}\,\tr_S\ket{M_4^\ast}\!\bra{\bar W}$ from reservoir state $\ket a$ and $\sqrt{qr}\,\tr_S\ket{W}\!\bra{M_4}$
from $\ket b$; these equal $\pm\tfrac1{2\sqrt6}\big[\ket{00}(\bra{01}+\bra{10})-(\ket{01}+\ket{10})\bra{11}\big]$
with opposite signs, using $\omega+\omega^2=-1$, and cancel.
\emph{Decoding}: the unitary on $K_1K_2S_1$
\begin{gather*}
\ket{x_0^\ast}\mapsto\ket0\ket{g_1},\ \ket{111}\mapsto\ket1\ket{g_1},\ \ket{x_1^\ast}\mapsto\ket0\ket{g_2},\\
\ket{w_1}\mapsto\ket1\ket{g_2},\ \ket{w_0}\mapsto\ket0\ket{g_3},\ \ket{x_0}\mapsto\ket1\ket{g_3},\\
\ket{000}\mapsto\ket0\ket{g_4},\ \ket{x_1}\mapsto\ket1\ket{g_4}
\end{gather*}
aligns, for each reservoir state and value of $S_2$, the branch of input $\ket0$ with that of input $\ket1$. It
decodes every branch correctly except the reservoir-transfer branches ($\ket{1111}\to\ket{111}$ and $\ket{0000}\to\ket{000}$), which
are read as the wrong value, so the population error is $p$ for each input. The coherence is
$c=2\sqrt{qr}\big(\sqrt{\tfrac12\cdot\tfrac14}+\sqrt{\tfrac12\cdot\tfrac34}\big)=\sqrt{2qr}\,\tfrac{1+\sqrt3}2
=(1+\sqrt3)\sqrt{p(1-3p)}$, and $F_e=\tfrac14(2-2p+2c)$ gives the stated $F_e(p)$. As in Proposition~\ref{prop:k4}, the decoder for $(K,S_2)$ is
the complex conjugate of this one, applied to $K_1K_2S_2$. Maximizing over $p$ is elementary.

\end{proof}

\begin{figure*}[t]
\centering
\includegraphics[width=0.95\textwidth]{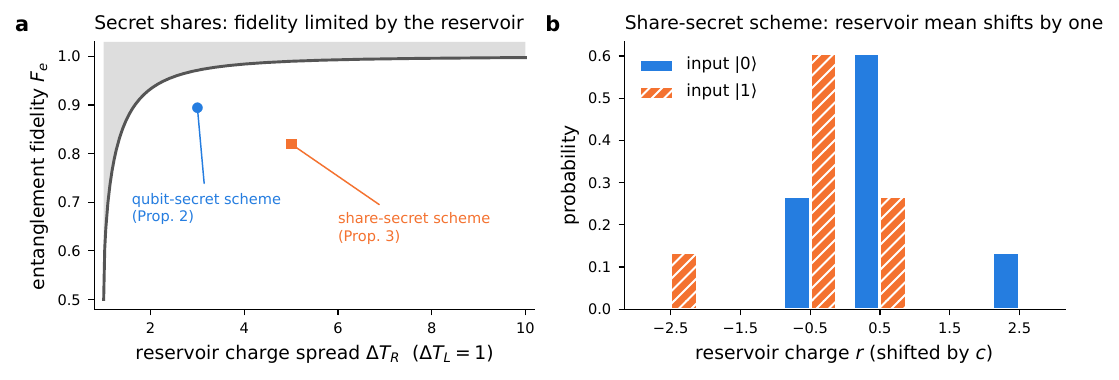}
\caption{(a) The fidelity bound of Theorem~\ref{thm:fid}, which covers both notions of secrecy (Sec.~\ref{sec:general}), as a
function of the reservoir's charge spread ($\Delta T_L=1$); the shaded region is excluded. Points: the explicit schemes of
Propositions~\ref{prop:k4} (qubit secrecy, $\Delta T_R=3$) and \ref{prop:share} (share secrecy, $\Delta T_R=5$).
(b) Reservoir charge distribution of the share-secret scheme \eqref{eq:share} at $p=p^\ast$ for inputs $\ket0$
and $\ket1$; the means differ by one unit, as Theorem~\ref{thm:budget}(b) requires.}
\label{fig:num}
\end{figure*}

Figure~\ref{fig:num} places both schemes against Theorem~\ref{thm:fid}. Their reservoirs, of charge spread $3$
and $5$, exceed the minima $1.63$ and $1.30$ that the theorem requires for their fidelities, so neither saturates
it. The gap may reflect constraints of the access structure, which the reservoir bound does not see, as well as
the possible suboptimality of the two constructions. For these two
constructions, share secrecy lowers the fidelity by about $0.075$ relative to qubit secrecy, because now each
input must transfer charge to the reservoir; whether the optima differ by as much is open. In both schemes the
populations of the decoded qubit are set by the reservoir-transfer branches alone and the rest of the loss is dephasing, the
reservoir having acquired partial ``which-charge'' information.

The general model imposes covariance on the encoder only, and Theorems~\ref{thm:budget} and \ref{thm:fid}
hold for arbitrary decoders; the decoders above nonetheless conserve the charge (Sec.~\ref{sec:phys}).

\subsection{Upper bounds and the role of the key}

By Eq.~\eqref{eq:charge}, the reservoir charge of a covariant scheme is fixed by the output excitation number.
This turns the proof of Theorem~\ref{thm:fid} into a bound that sees the access structure.

\begin{proposition}[Concave upper bound]\label{prop:ub}
Let $p_x,q_x$ be the probabilities of output configuration $x$ (computational basis) for inputs $\ket0$
and $\ket1$, and for the decoder of $(K,S_i)$ let $y$ label the values of the remaining signals and $w$ the
total excitation number. Then
\begin{equation}
F_e^{(i)}\le\frac12\Big[1+\sum_{y,w}\sqrt{P_0(y,w)\,P_1(y,w+1)}\Big],
\label{eq:ub}
\end{equation}
with $P_0,P_1$ the corresponding marginals of $p,q$. Secrecy imposes linear constraints on $(p,q)$, and the
maximum of $\min_i$ of the right-hand side over feasible $(p,q)$ is a concave program.
\end{proposition}
\begin{proof}
As in Theorem~\ref{thm:fid}, $F_e^{(i)}\le\tfrac12[1+F(\rho^0_{\bar AR},\rho^1_{\bar AR})]$, with $\bar A$ the
remaining signals. Measuring them in the computational basis and $R$ in its charge basis cannot decrease the
fidelity. Because $V\ket i$ lies in the eigenspace $t_i-c$ of the total charge, the reservoir charge on
configuration $x$ is $t_i-c-t_P(x)$, so equal reservoir charges for the two inputs pair excitation numbers $w$
and $w+1$. The Bhattacharyya coefficient that results is a sum of geometric means of linear functions of
$(p,q)$, hence concave.
\end{proof}

For the schemes of Propositions~\ref{prop:k4} and \ref{prop:share} the inner step is tight: the Bhattacharyya
coefficient of their $(S_2,R)$ statistics equals their coherence $c$. Two monotonicity properties hold under
either notion of secrecy. Discarding a signal turns an $(n+1)$-clone scheme into an $n$-clone scheme with the
same fidelities, secrecy and covariance, so $F^{\rm opt}_{n+1,|K|}\le F^{\rm opt}_{n,|K|}$; appending a key qubit
in a fixed charge eigenstate preserves all three, so $F^{\rm opt}_{n,|K|+1}\ge F^{\rm opt}_{n,|K|}$.

Table~\ref{tab:bracket} brackets the optimum. For two clones the lower values are the closed forms of
Propositions~\ref{prop:k4} and \ref{prop:share}; for three clones they are the best schemes found
numerically (Appendix~\ref{app:num}). The upper values are optima of the concave program of Proposition~\ref{prop:ub}, evaluated numerically
(two interior-point and first-order solvers agree to $10^{-6}$; we give no dual certificate). For three
clones under qubit secrecy, a three-qubit key ($0.9447$) exceeds this numerically evaluated bound for every
two-qubit key ($0.9215$) by $0.023$, far above solver precision, so within that precision
$F^{\rm opt}_{3,3}>F^{\rm opt}_{3,2}$: enlarging the key helps. That the size of the key is itself a
resource, and not only a security parameter, also appears in private distributed sensing, where bounds on
the rank of the key constrain the attainable precision \cite{KandirmazKeyRank}. A larger key does not hold
the input-dependent charge: by Theorem~\ref{thm:budget}(b) that must still be transferred to the reservoir.
What it provides is more charge sectors, and more correlations within them, to encode in while every share
stays secret.

\begin{table}[h]
\centering\small
\begin{tabular}{lcccc}
\toprule
& \multicolumn{2}{c}{qubit secrecy} & \multicolumn{2}{c}{share secrecy}\\
& scheme & bound & scheme & bound\\
\midrule
$n=2$, $|K|=2$ & $0.8943^{a}$ & $0.9223$ & $0.8197^{b}$ & $0.9223$\\
$n=3$, $|K|=2$ & $0.8565^{c}$ & $0.9215$ & $0.7320^{c}$ & $0.9215$\\
$n=3$, $|K|=3$ & $0.9447^{c}$ & $0.9586$ & $0.8403^{c}$ & $0.9485$\\
\bottomrule
\end{tabular}
\caption{Fidelity of covariant encrypted cloning with secret shares. ``Scheme'': an achievable value;
``bound'': numerically evaluated optimum of the concave relaxation \eqref{eq:ub}, an upper bound on every scheme.
$^a$Proposition~\ref{prop:k4}. $^b$Proposition~\ref{prop:share}. $^c$Numerical scheme, Appendix~\ref{app:num}.}
\label{tab:bracket}
\end{table}

\section{Physical realization and the energy cost of secrecy}\label{sec:phys}

\subsection{Charge-conserving hardware}

In most qubit platforms the natural charge is the excitation number: with $\ket1$ the excited state of a qubit of
frequency $\omega$, $H=\hbar\omega\sum_j\ket1\!\bra1_j$ is the energy up to a constant. Note that the convention
$T=Z/2$ of Sec.~\ref{sec:ec} makes $T=-H/\hbar\omega$ up to a constant, so a branch with more excitations
carries \emph{less} charge: the charge statements of Sec.~\ref{sec:ec}, such as the one-unit drop of
$\langle T_R\rangle$ in Fig.~\ref{fig:num}(b), appear with the opposite sign when read as energies below.
Exchange (XY, iSWAP-type)
couplings, $X_iX_j+Y_iY_j$, and controlled-phase gates commute with it and conserve the excitation number;
single-qubit flips do not, and are supplied by external drives.

The schemes of Sec.~\ref{sec:ec} need no operation that changes the excitation number. A covariant isometry maps each charge sector of the input to one
of the output, so it extends, sector by sector, to an excitation-conserving unitary on the input qubit and
ancillas prepared in a basis state. For Eq.~\eqref{eq:explicit}, the reservoir is three qubits with
$\ket0_R=\ket{000}$, $\ket1_R=\ket{111}$; the outputs have $2$ and $3$ excitations for inputs $\ket0,\ket1$, so
six ancilla qubits holding two excitations suffice (seven output qubits). For Eq.~\eqref{eq:share}, the reservoir
is five qubits with $\ket d=\ket{00000}$, $\ket a=\ket{11000}$, $\ket b=\ket{11100}$, $\ket{d'}=\ket{11111}$; all
branches have $4$ or $5$ excitations, so eight ancilla qubits holding four excitations suffice. The decoders
conserve excitations too. That of Proposition~\ref{prop:share} is a three-qubit unitary: with the register
$\ket{g_1},\dots,\ket{g_4}=\ket{11},\ket{10},\ket{01},\ket{00}$ it maps each basis state to one of equal
excitation number. That of Proposition~\ref{prop:k4} needs one ancilla qubit in $\ket1$ and a three-qubit register
($\ket{g_0},\ket{g_1},\ket{g_2}=\ket{111},\ket{110},\ket{000}$), completed by
$\ket{x_0^\ast}\mapsto\ket1\ket{101}$, $\ket{x_1^\ast}\mapsto\ket0\ket{101}$, $\ket{w_0}\mapsto\ket0\ket{011}$; we
checked that both maps are excitation-conserving isometries that reproduce the fidelities of
Propositions~\ref{prop:k4} and \ref{prop:share} for both signals. By Theorem~\ref{thm:budget}(b) the reservoir
qubits cannot be returned to their initial state: they hold one input-dependent excitation and are discarded.

\subsection{The energy imprint of secrecy}

Many protocols instead change the excitation number of the qubits with a control field---a microwave or laser
pulse---that is then discarded. The field is not a charge eigenstate, so the channel it induces need not be
covariant, and Theorems~\ref{thm:budget} and \ref{thm:fid} do not apply as stated. Their proofs, however, use only
conservation of the total charge.

\begin{theorem}[Fluctuation bound]\label{thm:var}
Let the initial state be $\rho_L\otimes\alpha_A\otimes\xi_C$, with ancillas $A$ in a state $\alpha$ of charge
fluctuation $\sigma_A$ and a control system $C$ in a state $\xi$ of charge fluctuation $\sigma_C$, neither
depending on the input, and let a unitary $U$ conserving $T_L+T_A+T_C$ map them to shares $P$ and a discarded
rest $R$. If every share is secret, then $\langle T_R\rangle_{1}-\langle T_R\rangle_{0}=t_1-t_0$ exactly, and the
entanglement fidelity of recovery from any authorized set obeys
\begin{equation}
\begin{aligned}
1-F_e\ &\ge\ \frac12\left[1-\frac{\sigma_0+\sigma_1}{\sqrt{(\sigma_0+\sigma_1)^2+\Delta T_L^2}}\right]\\
&\ge\ \frac12\left[1-\frac{2\bar\sigma}{\sqrt{4\bar\sigma^2+\Delta T_L^2}}\right],
\end{aligned}
\label{eq:var}
\end{equation}
where $\sigma_i$ is the standard deviation of $T_R$ for input $\ket i$ and
$\bar\sigma=\sigma_C+\tfrac w2$, $w=\Delta T_P+2\sigma_A$. For large $\bar\sigma$ the bound is
$1-F_e\gtrsim\Delta T_L^2/(16\bar\sigma^2)$.
\end{theorem}
\begin{proof}
Conservation gives $\langle T_P\rangle+\langle T_R\rangle=t_i+\langle T_A\rangle+\langle T_C\rangle$ for input
$\ket i$; secret shares fix $\langle T_P\rangle$, which gives the first statement. The proof of
Theorem~\ref{thm:fid} up to the Bhattacharyya coefficient $B$ of the two $T_R$ distributions is unchanged:
$1-F_e\ge\tfrac12(1-B)$. Among all pairs of distributions with means differing by $\Delta T_L$ and standard
deviations $\sigma_0,\sigma_1$, the largest Bhattacharyya coefficient is
$(\sigma_0+\sigma_1)/[(\sigma_0+\sigma_1)^2+\Delta T_L^2]^{1/2}$, attained by two-point distributions
\cite{Nishiyama}; this gives the first inequality. For the second, $U^\dagger T_RU=T_L+T_A+T_C-U^\dagger T_PU$ and
standard deviations are subadditive: $0$ for $T_L$ on a basis input, $\sigma_A$, $\sigma_C$, and at most
$\Delta T_P/2$ for the shares, so $\sigma_i\le\bar\sigma$. Since the lower bound decreases monotonically
with $\sigma_0+\sigma_1$, this gives the second inequality. If $\alpha$ or $\xi$ is mixed, its purifying
system is included in the discarded rest and $R$ is taken as the subsystem of that extended environment
carrying $T_R$; neither step above changes.
\end{proof}

The moment inequality behind the first bound is tight for distributions with the prescribed means and
variances \cite{Nishiyama}, and for ancillas in a charge eigenstate $w=\Delta T_P$.
For a qubit with $H_L=\hbar\omega\ket1\!\bra1$ and $H$ the conserved energy, the theorem says two things in
measurable terms. First, secrecy leaves an exact energy imprint: whatever the protocol, key size or decoder, the
mean energy of the discarded degrees of freedom is one quantum higher for input $\ket1$ than for $\ket0$,
$\langle H_R\rangle_1-\langle H_R\rangle_0=\hbar\omega$. The imprint concerns these final mean energies, not the
energy that any one part, such as the control field, gives up. Second, the imprint limits recovery through the
energy standard deviations $s_i$ of $H_R$ for input $\ket i$,
\begin{equation}
1-F_e\ \ge\ \frac12\left[1-\frac{s_0+s_1}{\sqrt{(s_0+s_1)^2+(\hbar\omega)^2}}\right].
\label{eq:energyvar}
\end{equation}
The mechanism is ``which-charge'' information: the two energy distributions of the discarded system have means
one quantum apart, and their distinguishability bounds the coherence that the decoder can restore.
Conversely, $F_e\le\tfrac12[1+F(\rho_R^0,\rho_R^1)]$ gives $F(\rho_R^0,\rho_R^1)\ge2F_e-1$: at high fidelity the
discarded system carries the unit of energy but learns almost nothing about the input. Tightness of the moment
step alone does not imply that an encrypted-cloning scheme attains Eq.~\eqref{eq:var}; for coherent control
fields, Proposition~\ref{prop:attain} below establishes asymptotic attainability of its leading-order form.

\subsection{Coherent control fields}

\begin{figure}[t]
\centering
\includegraphics[width=\columnwidth]{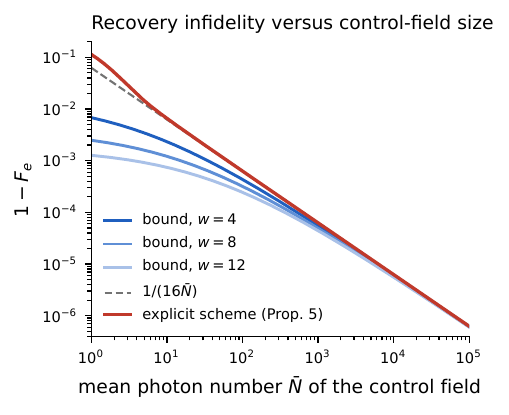}
\caption{Lower bound of Theorem~\ref{thm:var} on the infidelity of encrypted cloning with secret shares, for a
control field in a coherent state with $\bar N$ photons and a unit logical charge gap, at three values of the
effective charge width $w=\Delta T_P+2\sigma_A$. Dashed: the large-$\bar N$ form $1/(16\bar N)$ of Eq.~\eqref{eq:energy}.
Red: infidelity of the explicit scheme of Proposition~\ref{prop:attain}, which approaches the bound as $\bar N$
grows.}
\label{fig:photon}
\end{figure}

The resource in Eq.~\eqref{eq:var} is charge \emph{fluctuation}, not mean energy. For a control mode in a coherent
state, $\sigma_C^2=\bar N$, and for $\Delta T_L=1$
\begin{equation}
1-F_e\ \gtrsim\ \frac1{16\bar N},\qquad \bar N\ \gtrsim\ \frac{1}{16\,(1-F_e)} ,
\label{eq:energy}
\end{equation}
valid for $\bar N\gg w^2$ (Fig.~\ref{fig:photon}). With $w=4$, two clones, a two-qubit key and no further
ancillas, $1-F_e=10^{-3}$ requires $\bar N\gtrsim35$ and $10^{-4}$ requires $\bar N\gtrsim529$. For other field states
the translation into mean energy differs: a Fock state has $\sigma_C=0$, a thermal state $\sigma_C^2=\bar
N(\bar N+1)$ and squeezed vacuum $2\bar N(\bar N+1)$, so the coherent-state cost is that of Poissonian
sources such as lasers and microwave drives, not a law for every field. $\bar N$ is the size of the field
before the operation, not the energy it exchanges. The shares' own charge width counts too, through $w=\Delta T_P+2\sigma_A$: with enough charge sectors among
the output qubits no control field is needed at all, which is how the covariant schemes of
Sec.~\ref{sec:ec} avoid one.

The leading-order bound is asymptotically attainable. The construction converts the energy-encoded input into
a charge-neutral encrypted clone and lets the control field absorb the input's quantum.

\begin{proposition}[Attainability]\label{prop:attain}
Let $\ket{a_0},\ket{a_1}$ be an encrypted-cloning encoding of a qubit, with no conservation constraint, in which
every share is secret and every key--signal pair recovers the input exactly, such as the canonical encoder
\cite{YamaguchiKempf} (any leftover register, in a fixed charge sector independent of the input, is discarded), and encode
every share qubit in dual-rail form, so
that every share has a fixed charge. With a control mode in a coherent state of mean $\bar N$, Poisson weights
$p_n$, and ancillas in a charge eigenstate supplying the shares' charge, the charge-conserving isometry
$\ket0_L\ket n\mapsto\ket{a_0}\ket n$, $\ket1_L\ket n\mapsto\ket{a_1}\ket{n+1}$ keeps every share secret and
allows recovery from every authorized set with
\begin{equation}
F_e=\tfrac12\big(1+B_{\bar N}\big),\qquad B_{\bar N}=\sum_n\sqrt{p_np_{n-1}}=\Big\langle\sqrt{n/\bar N}\Big\rangle_p ,
\label{eq:attain}
\end{equation}
so that $1-F_e=1/(16\bar N)+O(\bar N^{-2})$, the large-$\bar N$ form of Eq.~\eqref{eq:var}. Recovery is
understood in the dual-rail encoding; our general setting places no covariance constraint on the decoder.
\end{proposition}
\begin{proof}
For input $\alpha\ket0+\beta\ket1$ the output is $\alpha\ket{a_0}\ket{\phi_0}+\beta\ket{a_1}\ket{\phi_1}$ with
$\ket{\phi_1}$ the field state shifted by one quantum, so $|\langle\phi_0|\phi_1\rangle|=B_{\bar N}$. A secret share
has the same reduced state for both $\ket{a_i}$ and no cross term, so the field changes nothing there. An
authorized set recovers $\ket{a_i}$ exactly; its decoder therefore returns the qubit with coherence reduced by
$\langle\phi_1|\phi_0\rangle$, whose phase it corrects, giving $F_e=\tfrac12(1+B_{\bar N})$. Since the field
states are pure, $F_e\le\tfrac12[1+F(\rho_R^0,\rho_R^1)]$ shows that no decoder does better. Finally
$p_{n-1}/p_n=n/\bar N$ gives the second form of $B_{\bar N}$, and expanding $\sqrt{n/\bar N}$ about its mean with
$\mathrm{Var}(n)=\bar N$ gives $B_{\bar N}=1-1/(8\bar N)+O(\bar N^{-2})$.
\end{proof}

For two clones we checked Eq.~\eqref{eq:attain} with the canonical encoder and a truncated field: the secrecy
residual is below $10^{-15}$, the optimal decoder found by semidefinite programming reproduces
$\tfrac12(1+B_{\bar N})$, and the infidelity exceeds the first bound of Eq.~\eqref{eq:var} by $7\%$, $2\%$ and
$0.6\%$ at $\bar N=10$, $30$ and $100$ (Fig.~\ref{fig:photon}). The leading constant $1/16$ of
Theorem~\ref{thm:var} therefore cannot be increased. Physically, the input's quantum ends up as one photon more or less in a field
of $\bar N$ photons, which carries the charge away while revealing almost nothing about the input.

Equation~\eqref{eq:energy} parallels the conservation-law limits on gates driven by quantized fields, whose
error scales as the inverse photon number \cite{Ozawa2002,GeaBanacloche2002,GeaBanacloche2006}, and
Theorem~\ref{thm:var} belongs to the family of trade-offs between implementation or recovery error and the
energy fluctuation or coherence of the apparatus \cite{Tajima2018,Tajima2020,TajimaSaito,TajimaTK,Tajima2025}.
\subsection{Relation to the recovery bound of Tajima and Saito}\label{sec:relation}

The closest result is the recovery bound of Tajima and Saito \cite{TajimaSaito}, and it is worth setting out
exactly how the two are related. Take the input $L$ as their system, ancillas and control as the environment,
an authorized set as the accessible output and everything else as the inaccessible one. Secrecy of each share
makes the mean charge of the authorized set input-independent, so the whole logical charge change is lost, and
for an equal mixture of the two basis inputs their Eq.~(G6) gives $1-F_e\gtrsim\Delta T_L^2/(16\bar V)$ once the charge gap in their bound
is subleading to $\sqrt{\bar V}$, with $\bar V$ the charge variance of the inaccessible output. The leading constant is the one that appears in
Theorem~\ref{thm:var}. The two bounds involve different inaccessible subsystems and different fluctuation
measures, and since
$\mathrm{Var}(T_R+T_{\bar A})=\mathrm{Var}(T_R)+\mathrm{Var}(T_{\bar A})+2\,\mathrm{Cov}(T_R,T_{\bar A})$
with a covariance of either sign, neither is asserted to dominate the other in general. What
Theorem~\ref{thm:var} adds is specific to this task.

\begin{enumerate}\setlength\itemsep{0pt}
\item[(i)] \emph{It involves only what is discarded.} The fluctuations $\sigma_i$ in Eq.~\eqref{eq:var} are
those of the discarded rest $R$, whereas the inaccessible output of Ref.~\cite{TajimaSaito} also contains the
unauthorized signals. For encrypted cloning those signals are secret by construction, so the resource the
bound charges for is carried by $R$ alone---the part a designer chooses when sizing ancillas or a control
field.
\item[(ii)] \emph{It fixes a mean, not only a variance.} Secrecy forces
$\langle T_R\rangle_1-\langle T_R\rangle_0=t_1-t_0$ exactly, whatever the protocol, key size or decoder. This
equality is a prediction in its own right---one quantum of energy, for an energy-encoded qubit---and does not
follow from a bound on fluctuations.
\item[(iii)] \emph{Its moment step is tight at every variance,} not only asymptotically, because the extremal
pair of distributions is attained \cite{Nishiyama}.
\item[(iv)] \emph{Its leading constant cannot be increased.} Proposition~\ref{prop:attain} exhibits a scheme
that reaches $1-F_e=1/(16\bar N)+O(\bar N^{-2})$, so no sharpening of the argument can replace $1/16$ by a
larger coefficient.
\end{enumerate}

The physics specific to encrypted cloning is that no operation is prescribed: confidentiality alone forces the
whole logical charge change out of every authorized set at once.

\section{Discussion}

Under a conservation law, the confidentiality of encrypted cloning has a physical price. If decryption is to
be perfect, the key carries the logical charge and cannot be secret; its charge spread controls the leakage per
key share. If every share is to be secret, the charge is exported to a reservoir, which thereby learns
``which charge'' and degrades the decrypted state; the reservoir must have a charge spread of order
$\Delta T_L/\sqrt{1-F_e}$ to reach fidelity $F_e$. Neither statement depends on a particular protocol.

The obstruction comes from encoding the logical qubit in states of different charge. In a dual-rail qubit,
$\ket{0_L}=\ket{10}$ and $\ket{1_L}=\ket{01}$ have the same excitation number, so $\Delta T_L=0$ and none of our
bounds applies: with every qubit of the canonical protocol in dual-rail form, beam splitters and controlled-phase
gates implement it exactly while conserving excitations. The cost is moved rather than removed when the
unknown state arrives in an energy-split encoding, since converting it to dual-rail form changes the
excitation number and is itself subject to conservation-law limits \cite{Ozawa2002,Tajima2018};
Proposition~\ref{prop:attain} gives the price of that conversion, $1-F_e\simeq1/(16\bar N)$ for a coherent field. For
energy-encoded qubits, the message is that secrecy is paid for in the energy fluctuations of what is
discarded.

The general statements build on the complementary-channel analysis of covariant error
correction \cite{Hayden2021,Faist2020,TajimaSaito,LiuZhou}; what is specific is the access structure, whose
non-empty core turns the Eastin--Knill obstruction into a statement about the key, and the secrecy
requirement, which turns it into a statement about the reservoir. The results complement work on
superselection rules in cryptography, where the absence of a shared reference frame enables data hiding
\cite{VerstraeteCirac,BRS2007} but does not enhance security against parties who share reference systems
\cite{KitaevMayersPreskill}; in encrypted cloning the symmetry acts against secrecy. The constraint matters
wherever encryption is implemented with charge-conserving interactions, such as excitation-number-conserving
gates in superconducting or trapped-ion processors, and the bounds above quantify the leakage or reservoir
resources such an implementation must provide.

We have analysed recovery from each authorized set separately. Single use of the key is a separate
property: with approximate recovery, two authorized sets used at once are limited by approximate-cloning
bounds rather than excluded outright, and we have not studied that joint task.

Open problems are proving that the two-clone schemes are optimal, which numerical optimization over all
covariant schemes supports but which requires closing the gap in Table~\ref{tab:bracket}; closed-form schemes
for more clones, where increasing the key size may improve recoverability; what the charge budget costs the
metrological use of encrypted cloning, in which both the Fisher information broadcast to the authorized sets
\cite{KandirmazPRA} and the key-rank trade-offs of private distributed sensing \cite{KandirmazKeyRank} should
feel Theorem~\ref{thm:budget}; and extensions to qudits and non-Abelian symmetries.

\medskip
\noindent\textit{Data availability.} The Supplemental Material contains the code (NumPy and CVXPY), the
Choi operators of Table~\ref{tab:bracket} and Fig.~\ref{fig:sdp}, and a script that checks the closed-form
results of Propositions~\ref{prop:k4}, \ref{prop:share} and \ref{prop:attain}, Sec.~\ref{sec:phys} and
Theorem~\ref{thm:var}.

\appendix
\section{Numerical checks}\label{app:num}
\begin{figure}[!htb]
\centering
\includegraphics[width=0.95\columnwidth]{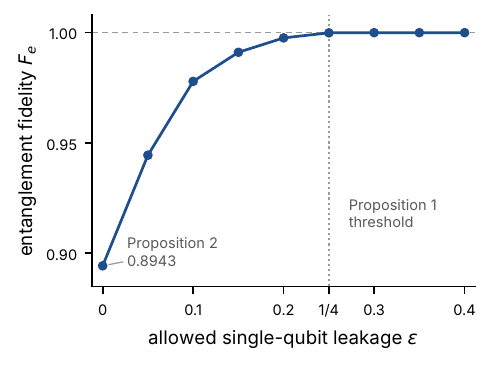}
\caption{Numerical check: best entanglement fidelity found by alternating SDPs for covariant encrypted cloning
($n=2$, two-qubit key) versus the allowed single-qubit leakage $\varepsilon$. Unit fidelity is reached, to
within $10^{-4}$, at $\varepsilon=1/4$, the threshold of Sec.~\ref{sec:leak} attained exactly by
Proposition~\ref{prop:flag}; at $\varepsilon=0$ the value equals Proposition~\ref{prop:k4}.}
\label{fig:sdp}
\end{figure}

To test the constructions we optimized over \emph{all} covariant encoders $L\to KS_1\cdots S_n$ and decoders
$(K,S_i)\to L$, maximizing $\min_iF_e^{(i)}$. For fixed decoders the fidelities are linear in the encoder's Choi
operator $J$; we maximize $t$ subject to $J\succeq0$, $\tr_{\mathrm{out}}J=\mathbb{1}_L$, $\tr[M_iJ]\ge t$,
covariance and secrecy, and for fixed $J$ each decoder solves a separate SDP (seesaw). Covariance is imposed by
writing $J=\bigoplus_gJ_g$ over the eigenspaces of $-T_L^{T}\otimes\mathbb{1}+\mathbb{1}\otimes T_P$, the
covariant-Choi parametrization of Ref.~\cite{DArianoLoPresti} specialized to $U(1)$; exact
secrecy as linear equalities $J_X=\mathbb{1}_L\otimes\omega_X$ on the reduced Choi operators of the protected
subsystems; approximate qubit secrecy through trace-norm constraints on the six Pauli-eigenstate outputs of each
qubit, which suffices by the phase-covariance argument of Sec.~\ref{sec:leak}. Solver: CVXPY with SCS (tolerance
$10^{-6}$--$10^{-7}$); iteration stops when the fidelity changes by less than $10^{-5}$ (at most 60 rounds).
Random starts: 4 per value of $\varepsilon$ in Fig.~\ref{fig:sdp}; at $\varepsilon=0$, $n=2$: at least 2 (qubit) and 11
(share; some starts stop at $0.747$); $n=3$, $|K|=2$: 3 (qubit) and 2 (share); $n=3$, $|K|=3$: 1 each, run to a
plateau.

\emph{Agreement with the constructions.} For $n=2$ the best values found, $0.89434$ (qubit secrecy) and
$0.81971$ (share secrecy), agree with Propositions~\ref{prop:k4} and~\ref{prop:share} to $10^{-5}$, and the
best numerical value found in Fig.~\ref{fig:sdp} reaches unity at the threshold of
Proposition~\ref{prop:flag} to within $10^{-4}$ ($0.99991$ at $\varepsilon=1/4$), where
Proposition~\ref{prop:flag} attains it exactly. We take this as evidence, not proof, that the two-clone
schemes are optimal. In the
numerical $\varepsilon=0$ schemes the output charge is input-independent to $10^{-4}$ and the reservoir carries the full
unit (qubit secrecy, $n=2,3$, $|K|=2,3$; share secrecy, $n=2$); at $\varepsilon=1/4$ the key qubits leak
$D\simeq0.50$, the signals less than $10^{-2}$, and the reservoir carries $0.0007$ of the charge.

\emph{Reliability of the numerical schemes.} For each scheme in Table~\ref{tab:bracket} the
trace-preservation residual is below $2\times10^{-10}$, the covariance residual is zero by construction and
the secrecy residual is below $5\times10^{-11}$. The smallest eigenvalue of the raw seesaw solutions lay
between $-2\times10^{-8}$ and $-2.7\times10^{-6}$, the largest values belonging to the schemes of
Fig.~\ref{fig:sdp}. Every operator we report has therefore been mixed with the covariant, secret, full-rank
channel $\mathbb{1}_L\otimes\mathbb{1}/2^{m}$ at weight
$\lambda=2^m|\lambda_{\min}|/(1+2^m|\lambda_{\min}|)\le4.3\times10^{-5}$, which leaves trace preservation,
covariance and the leakage constraints unchanged and lowers each fidelity by at most $\lambda$; the resulting
operators are positive to machine precision. The mixing removes the negativity but not the linear residuals
above, so the tabulated values are achievable up to corrections of order $10^{-5}$; we do not claim exact feasibility. Decoder
fidelities agree across decoders to $3\times10^{-5}$. Without covariance the method returns $0.99995$ ($n=2$)
and $0.9998$ ($n=3$, $|K|=2$).

\emph{Upper bounds.} The program of Proposition~\ref{prop:ub} has $2^{n+|K|}$ variables per input, linear
secrecy constraints on the marginals of $(p,q)$, and an objective that is a sum of geometric means. Clarabel
reports optimal solutions for all six cases; for $n=3$, $|K|=3$ (qubit secrecy) SCS at tolerance $10^{-9}$
agrees to $10^{-6}$. The table rounds up. Optimizing the same objective over the full covariant, secret Choi
operator gives the same $n=2$ values.

\end{document}